%% file: main.tex
\PassOptionsToPackage{table}{xcolor}
\documentclass[acmsmall,screen]{acmart}

\acmJournal{TAAS}

\usepackage{booktabs}
\usepackage{algorithm}
\usepackage{algpseudocode}
\usepackage{float}
\usepackage{microtype}
\usepackage{tabularx}
\usepackage{colortbl}
\usepackage{enumitem}

\def\q{\mathbf{q}}

\definecolor{TabHeaderBg}{RGB}{238, 242, 246}
\definecolor{TabGroupBg}{RGB}{246, 246, 246}
\definecolor{OursRowBg}{RGB}{230, 244, 241}
\definecolor{GainGreen}{RGB}{18, 130, 95}
\definecolor{LossRed}{RGB}{185, 55, 55}
\newcommand{\dinc}[1]{\textcolor{GainGreen}{\scriptsize(#1)}}
\newcommand{\ddec}[1]{\textcolor{LossRed}{\scriptsize(#1)}}
\newcommand{\tabsetup}{%
  \setlength{\aboverulesep}{0pt}%
  \setlength{\belowrulesep}{0pt}%
  \renewcommand{\arraystretch}{1.25}}
\AtBeginDocument{%
  \hypersetup{colorlinks=true, linkcolor=blue, citecolor=blue, urlcolor=blue}%
}



\title{Win the Whole, Not Every Individual: Efficient Compression of a Multi-Agent System}

\author{Wenxi Gan}
\email{wenxigan2-c@my.cityu.edu.hk}
\affiliation{%
  \institution{Department of Data Science, City University of Hong Kong}
  \city{Hong Kong}
  \country{China SAR}
}
\affiliation{%
  \institution{Shenzhen Loop Area Institute}
  \city{Shenzhen}
  \country{China}
}

\author{Fan Gao}
\affiliation{%
  \institution{School of Artificial Intelligence, Lanzhou University}
  \city{Lanzhou}
  \country{China}
}

\author{Cong Cao}
\affiliation{%
 \institution{School of Mathematics, Changsha University}
  \city{Changsha}
  \country{China}
}

\author{Fenglei Fan}
\email{hitfanfenglei@gmail.com}
\affiliation{%
  \institution{Department of Data Science, City University of Hong Kong}
  \city{Hong Kong}
  \country{China SAR}
}

\begin{abstract} 
Multi-agent systems are a powerful paradigm for tackling complex tasks by coordinating specialized large language model (LLM) agents that reason independently toward shared goals. Compared to a single model, hosting multiple foundation models simultaneously imposes severer GPU memory bottlenecks, especially at the edge. However, existing compression techniques mainly consider isolated models, ignoring the interplay among different models within the system. We first study why multi-agent compression should be optimized jointly at the system level. We then formulate system-level multi-agent compression as a constrained discrete resource allocation problem, abstracting compression choices into plug-and-play, model-agnostic candidate pools that maximize end-to-end task performance under a shared memory budget. To solve this combinatorial black-box search, we propose CAMP, a Constraint-Aware Multi-Agent ComPression framework combining offline resource lookup for zero-cost infeasibility screening, a preference-ranking surrogate sampler to focus search on promising feasible regions, and fresh-seed reevaluation with memory-aware selection to reduce selection bias. On a ten-agent workflow, CAMP discovers a mixed-precision configuration achieving 63.4\% accuracy on mathematics tasks---outperforming both the all-BF16 (\(58.4\%\)) and all-INT4 (\(50.4\%\)) baselines---while reducing observed GPU memory under shared deployment from 108.9~GiB to 57.0~GiB. We release our code and benchmark at
\url{https://github.com/WenxiGan/CAMP} for readers' free evaluation and use.
\end{abstract}

\begin{document}

\maketitle

\input{sections/1_introduction}
\input{sections/2_related_work}
\input{sections/3_method}
\input{sections/4_experiments}
\input{sections/5_conclusion}

\bibliographystyle{unsrtnat}
\bibliography{references}


\end{document}

%% file: sections/1_introduction.tex
\section{Introduction}

Multi-agent systems represent a fundamental shift in how we approach complex problems, moving from monolithic, single-model architectures to collaborative networks of specialized agents that each handle distinct tasks, reason independently, and coordinate toward shared goals~\citep{wu2023autogen,hong2024metagpt}. This division of labor mirrors how human organizations solve hard problems~\citep{qian2024chatdev}, and it delivers concrete advantages: modularity that lets developers improve or swap individual agents without rebuilding the whole system, robustness through redundancy when one agent fails, and the ability to combine narrow, highly capable models rather than relying on one generalist to do everything adequately~\citep{chen2025optimizing}. As tasks grow more intricate such as automating research pipelines, managing supply chains, or operating autonomous fleets, multi-agent systems are increasingly seen not as an incremental improvement but as the future: they turn AI from a single tool you query into a coordinated team you delegate to.

However, deploying a multi-agent system is considerably more complex than deploying a single model, and memory footprint is one of the most underappreciated bottlenecks. Each agent may require its own weights, configuration, and runtime footprint; consequently, a system with 10 specialized agents can demand nearly 10 times the model memory footprint. When these agents are built on large foundation models, the aggregate demand can quickly exceed the capacity of a single node or an on-premise cluster. This constraint is especially acute in edge and embedded deployments~\citep{lin2024awq}, where on-device memory and storage are fixed and limited, forcing difficult trade-offs between resources and the performance of a multi-agent system. For model deployment, compression is a practical means of cutting overhead, and the established toolkit includes pruning, quantization, knowledge distillation~\citep{hinton2015distilling}, and low-rank decomposition~\citep{sainath2013low}. Pruning strips away redundant weights, channels, or structural components from neural networks~\citep{frantar2023sparsegpt,men2025shortgpt}. Quantization lowers the numerical precision of weights and activations~\citep{xiao2023smoothquant}, thereby shrinking memory footprints. Knowledge Distillation transfers knowledge from a large teacher model into a compact student model~\citep{hinton2015distilling}. Low-Rank Decomposition approximates weight matrices as products of lower-dimensional factors~\citep{sainath2013low,denton2014exploiting}, an idea that tensor decomposition carries over to higher-order parameter structures~\citep{novikov2015tensorizing}. More recently, Fan \textit{et al.}~\citep{fan2024hypercompression} draw on ergodic theory~\citep{walters1982introduction} to propose a distinct compression paradigm: irrational winding (the Birkhoff format), which generates dense trajectories across the parameter domain. The same approach has been extended to SAM and its variants~\citep{fan2025compresssam}, demonstrating its applicability to large segmentation foundation models.


It can be seen that existing compression methods are predominantly designed for isolated models. Although these methods can be transferred to multi-agent systems and applied to each component independently, they serve only as building blocks and do not address the compression of the system as a whole. As we know, model compression probably will introduce errors. From the perspective of general system theory~\citep{vonBertalanffy1950}, system-level behavior emerges not only from individual components but also from their interactions. In a multi-agent system, downstream agents may tolerate or correct errors introduced by a compressed upstream model, \textit{i.e.}, individual agents may be wildly wrong locally while the aggregate output remains correct. In contrast, small perturbations may be amplified along the dependency chain. Moreover, the sensitivity of a model to compression is dependent on other models in the same system. 

Therefore, we argue that compressing a system of agents constitutes a \textbf{new research problem}, rather than a straightforward extension or repeated application of existing techniques. All component models with correlated sensitivity behaviors compete for a shared GPU-memory budget, making the compression decision for one agent inherently dependent on those for the others. These execution and resource dependencies introduce challenges that are absent from conventional single-model compression. The central need is to preserve the performance of the whole system instead of the individual.

In this paper, we first conduct proof-of-concept experiments to confirm the necessity of system-level compression. We find that the behaviors of a multi-agent system in response to compression are indeed much more complex than those of a single model. We observe that: i) in a system, one model’s failure due to over-compression does not necessarily lead the system to generate a wrong answer; ii) in a system, one model’s sensitivity is dependent on other models; iii) in a system, the intra-layer sensitivity of a model is also dependent on other models, which is surprising because the intra-layer sensitivity of a model should be an intrinsic property. We think that intra-layer sensitivity depends on the specific capabilities and layers activated by a model’s role in the system. Because fully compressing each model independently ignores these cross-model dependencies and role-specific layer importance, compression decisions must be made at the system level rather than at the level of individual models.

Then, we formulate a framework for the multi-agent system compression as a constrained discrete resource allocation problem. We represent a multi-agent workflow as a directed graph whose topology, prompts, communication patterns, and execution rules remain fixed during compression. For each node, we construct a candidate set that includes the original model and variants obtained through different compression methods. When multiple nodes use the same variant of a shared base model, they share a single model instance in GPU memory to avoid redundant storage. Our objective is to jointly select a model variant for each node to maximize the end-to-end workflow performance under the shared memory and computational budgets. Here, we select the GPU memory as our target. Solving this problem presents three challenges: First, the number of possible configurations grows exponentially with the number of nodes, while evaluating each configuration requires executing the entire workflow. Second, in the memory budget, infeasible configurations are prone to generate during the search, which decreases the efficiency. Third, stochasticity in workflow execution can cause the search to favor configurations that perform well by chance. 

To address these challenges, we propose CAMP, a \textbf{C}onstraint-\textbf{A}ware \textbf{M}ulti-Agent Com\textbf{P}ression framework. \texttt{CAMP} first prepares frozen model variants and precomputes their memory requirements, allowing it to reject over-budget configurations without executing the workflow. It then fits a surrogate model to the normalized preference ranks of previously evaluated feasible configurations and uses its predictions to guide subsequent sampling. Evaluation results are cached to avoid redundant workflow executions. Finally, \texttt{CAMP} re-evaluates the top-ranked configurations using fresh execution seeds to reduce selection bias and favors configurations with lower memory requirements when their re-evaluation scores are sufficiently close. On a 10-node workflow, \texttt{CAMP}'s mixed-precision configuration improves the test accuracy on the mathematics suite from 58.4\% to 63.4\% while reducing GPU memory from 108.9~GiB to 57.0~GiB (a 47.7\% reduction), outperforming the all-INT4 baseline (50.4\% at 58.1~GiB). Extending the candidate set with the Birkhoff format further reduces memory to 55.2~GiB (49.3\% reduction) while retaining 60.6\% accuracy. Controlled experiments show that isolated-model scores are unreliable predictors of workflow performance, single-node sensitivity varies substantially across tasks, and the same precision change can help under one configuration and hurt under another—so compression decisions must be evaluated jointly in the target workflow. Our main contributions are as follows:

\begin{enumerate}[topsep=0pt, itemsep=2pt]

\item \textbf{A confirmation of the necessity of system-level compression.} We provide the proof-of-concept evidence that compression in multi-agent systems must be considered at the system level rather than by compressing each model independently. These findings motivate system-level compression methods that account for cross-model dependencies.

\item \textbf{A system-level formulation of multi-agent model compression.} We formulate model compression for multi-agent workflows as a joint discrete resource allocation problem under shared resource budgets. We propose \texttt{CAMP}, which combines offline memory estimation for feasibility screening, preference-ranking surrogate search with evaluation caching, and multi-seed re-evaluation with memory-aware selection to address the computational cost, resource constraints, and execution stochasticity of end-to-end workflow-level joint optimization. We believe our work opens doors for many research and translation opportunities. 

\item \textbf{Empirical evaluation and controlled diagnostic analyses.}
On a 10-node workflow, \texttt{CAMP} reduces observed GPU memory usage by 47.7\% while improving held-out accuracy by 5.0 percentage points over the all-BF16 reference. It also achieves 13.0 percentage points higher accuracy than the all-INT4 baseline with slightly lower memory usage. Our diagnostic experiments reveal that compression effects depend on both the target task and the compression choices at other nodes, providing empirical support for joint system-level optimization. 

\end{enumerate}


%% file: sections/2_related_work.tex
\section{Related Work}

\subsection{Post-Training Compression for Large Language Models}

Deploying large language models under tight GPU memory budgets relies heavily on post-training compression, primarily weight quantization and structured or unstructured pruning. Weight quantization reduces memory footprint by mapping floating-point parameters to low-bit integers. LLM.int8()~\citep{dettmers2022llmint8} isolates emergent outlier features to enable 8-bit matrix multiplication without degradation, while SmoothQuant~\citep{xiao2023smoothquant} migrates activation quantization difficulty into weights for W8A8 inference. Pushing further to 4-bit and 3-bit regimes, GPTQ~\citep{frantar2023gptq} uses approximate second-order information for layer-wise weight quantization, and AWQ~\citep{lin2024awq} preserves salient weight channels identified via activation magnitudes. Orthogonally, pruning removes redundant weights or layers: SparseGPT~\citep{frantar2023sparsegpt} achieves one-shot unstructured sparsity via Hessian-based weight updates, Wanda~\citep{sun2024wanda} prunes weights by the product of weight magnitude and input activation norm without retraining, and ShortGPT~\citep{men2025shortgpt} removes entire Transformer layers with low block influence.

\subsection{Compression in Multi-Agent Workflows}

LLM-based multi-agent frameworks---such as CAMEL~\citep{li2023camel}, AutoGen~\citep{wu2023autogen}, MetaGPT~\citep{hong2024metagpt}, and ChatDev~\citep{qian2024chatdev}---coordinate role-specialized agents across structured workflows to outperform single-model prompting on complex reasoning and software engineering tasks, but their multi-call execution substantially inflates memory and token overhead. To mitigate this cost, one line of work focuses on structural and communication sparsification. AgentPrune~\citep{zhang2025cut} introduces a plug-and-play framework that filters noisy or redundant information at both the token and channel levels while activating a sparse subset of contributing agents, substantially lowering inter-agent communication and token costs. AgentSlimming~\citep{chen2026agentslimming} addresses bloated graph-structured workflows by estimating agent importance, combining redundant node pruning with lower-cost model replacement, and validating each modification against the complete workflow's task score via a baseline-anchored acceptance rule to prevent performance collapse. Notably, its AgentQuant stage keeps the workflow graph fixed and tests lower-cost model replacements one node at a time, leaving joint multi-position interactions unexplored. Moving closer to model-level compression, AgentCompress~\citep{taha2026agentcompress} formulates multi-agent pipeline configuration as a task-aware dynamic compression and routing problem, selecting among compressed variants (e.g., quantized or mixed-precision versions) and full-capacity models during execution according to the complexity of each incoming task in a sequence.

In contrast, we formulate multi-agent compression as a pre-deployment, system-level configuration problem under a fixed coordination structure. Keeping agent roles, prompts, and communication edges intact, we abstract each model-call position into a candidate pool of compressed variants (e.g., quantized or pruned models) and jointly select a static configuration that fits a shared memory budget while preserving end-to-end task performance.

\subsection{Configuration Search in Compound AI Systems}

Prior work has extensively studied how model selection and routing affect the quality--cost trade-off in compound AI systems. For single-query routing and cascading, FrugalGPT~\citep{chen2023frugalgpt} chains LLMs sequentially with a learned scoring function to invoke stronger models only when needed, while RouteLLM~\citep{ong2025routellm} trains preference-based routers to dispatch queries between strong and weak models. In multi-module pipelines, DSPy~\citep{khattab2024dspy} compiles declarative LM programs by automatically optimizing prompts and demonstrations across stages, though typically with fixed model assignments. Because the number of joint model assignments grows exponentially with the number of modules, naive exhaustive search is impractical. LLMSelector~\citep{chen2025optimizing} addresses this by using an LLM evaluator to estimate per-module performance and iteratively allocating the highest-scoring model to each module, relying on the empirical assumption that end-to-end performance is monotonic in local module quality. SCOPE~\citep{huang2026scope} formulates budget-constrained model selection to meet quality requirements at lower API cost, incorporating statistical confidence bounds and the cost of confidence assessment to guide exploration efficiently. Taking a broader optimization perspective, Cognify~\citep{he2025cognify} jointly searches over models, prompts, and workflow structures; it leverages the tree-structured Parzen estimator (TPE)~\citep{bergstra2011algorithms}---widely implemented in hyperparameter optimization frameworks such as Optuna~\citep{akiba2019optuna} and extended to constrained black-box optimization via feasibility-aware ranking~\citep{watanabe2023ctpe}---to propose candidate configurations guided directly by task scores from complete workflow evaluations. At the deployment level, model variant selection must also account for hardware and system resource constraints. IPA~\citep{ghafouri2024ipa} jointly adjusts model variants, batch sizes, and resource allocation in an online inference pipeline to satisfy latency service-level objectives, estimating overall pipeline quality from the accuracy of individual stages. Similarly, Atlas~\citep{gravara2026atlas} jointly selects model variants and hardware placement under resource constraints, relying on a learned quality model to estimate end-to-end performance without executing every candidate.

To the best of our knowledge, our work is the first to introduce constraint-aware, end-to-end configuration search into multi-agent system compression. Rather than relying on local quality proxies or co-modifying prompts and topologies, our framework combines pre-execution memory screening with preference-ranking surrogate-guided end-to-end evaluation to capture cross-position interactions and identify memory-efficient configurations.

%% file: sections/3_method.tex
\section{Method}

\subsection{Problem Formulation}

Since compressing a multi-agent system is concerned, which is a new battlefield, we do not consider to improving the efficiency of single-model compression algorithm. Thus, we leverage the existing well-established techniques at different conditions, \textit{i.e.}, compression ratios and computational complexity; therefore, the problem of compressing a multi-agent system becomes the issue of resource allocation. Along this direction, as a feasibility study, we further simplify the problem by modularizing the compression process itself, treating compression as a generic, model-agnostic black-box operation, rather than adopting model-specific compression algorithms. Under this abstraction, the internal mechanics of specific compression techniques—such as quantization, pruning, or distillation—are encapsulated and decoupled from the underlying model architectures and parameters. Each compression choice acts as a plug-and-play module that transforms a base model into a compressed variant. 

We argue that such a simplification still makes sense methodologically and empirically. Methodologically, this simplification does not alter the essence of our research problem: the core challenge remains the examination of system-level redundancy and resource allocation. Empirically, general-purpose, model-agnostic compression techniques already achieve competitive performance comparable to model-specific designs in practice. For example, recent empirical benchmarks such as AgentCompress~\citep{taha2026agentcompress} demonstrate that  model-agnostic compression techniques—including post-training quantization and pruning—preserve agentic capabilities across diverse foundational LLM backbones, confirming that generic, plug-and-play compression modules are practically realizable.

\begin{figure}[t]
\centering
\includegraphics[width=\textwidth]{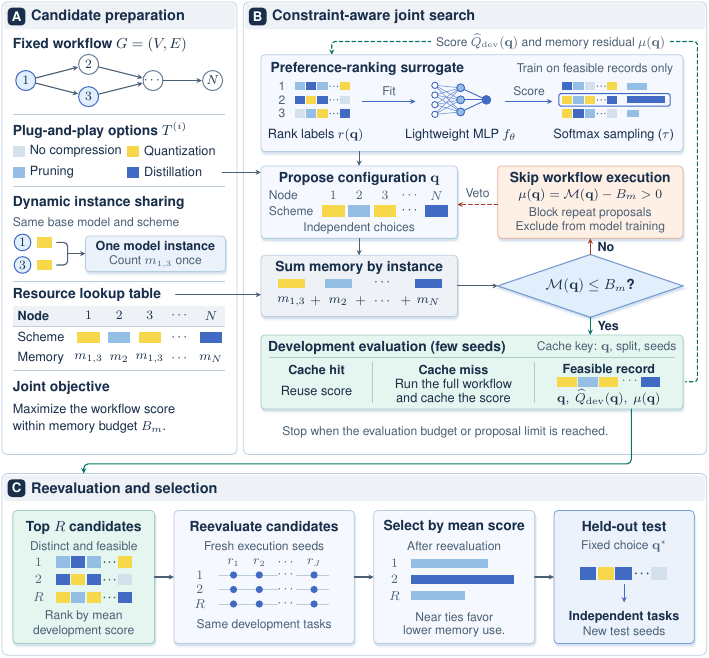}
\Description{A three-panel overview of \texttt{CAMP}. Panel A prepares candidate versions: each workflow node can use the BF16, INT8, or INT4 version of its original model, and estimated memory costs are stored in a lookup table. Panel B shows constraint-aware search: TPE proposes one joint configuration at a time; over-budget proposals record a constraint violation and skip task evaluation, while feasible configurations run on the development tasks and feed scores back to TPE. Panel C shows reevaluation and selection: each run reevaluates its top configurations with fresh execution seeds, selects one configuration, compares selections across runs, and evaluates the final configuration on held-out tasks.}
\caption{Overview of \texttt{CAMP}. (A) \textbf{Candidate preparation}: given a fixed workflow \(G=(V,E)\), each node \(i\) is equipped with plug-and-play compression options \(T^{(i)}\) (e.g., no compression, quantization, pruning, or distillation), and per-instance memory costs are precomputed in a lookup table to evaluate \(\mathcal{M}(\q)\) with dynamic instance sharing. (B) \textbf{Constraint-aware joint search}: the preference-ranking surrogate proposes a joint configuration \(\q\) and the offline memory gate checks \(\mathcal{M}(\q) \le B_m\) via the lookup table; over-budget proposals skip workflow execution and are retained solely for deduplication, whereas feasible proposals undergo few-seed development evaluation (with score caching) and feed both the score and memory margin back to guide subsequent proposals. (C) \textbf{Reevaluation and selection}: the top-\(R\) distinct feasible candidates are reevaluated on the same development tasks using fresh execution seeds; \texttt{CAMP} selects the final configuration \(\q^*\) by mean reevaluation score—breaking near-ties in favor of the smallest resource footprint—for independent held-out evaluation.}
\label{fig:overview}
\vspace{-0.5cm}
\end{figure}

Mathematically, as Figure~\ref{fig:overview} shows, we represent the workflow of a multi-agent system as a directed graph \(G=(V,E)\), where each node \(v_i\in V, i=1,\ldots,N,\) denotes a model and each directed edge \((i,j)\in E\) indicates that the \(j\)-th position receives intermediate outputs from the \(i\)-th position. In real world, distinct nodes may invoke the same underlying base model yet with different role prompts or inputs. Formally, the \(N\) nodes are partitioned into \(L\) (\(L \le N\)) disjoint subsets \(P_1, \ldots, P_L\), where all nodes in \(P_l\) share a common base model. Throughout compression, the workflow topology, prompts, communication edges, and execution rules remain fixed. The \(i\)-th node is associated with a set \(T^{(i)}=\{s_1^{i},s_2^{i},\cdots, s_K^{i}\}\), where \(s_k^{i}\) is a specific compression scheme, and \(K\) is the number of schemes. In particular, \(T^{(i)}\) includes a no-compression option, in case some models are already small or too fragile. Let \(\q=(q_1,\ldots,q_N)\) be a joint configuration, where \(q_i \in T^{(i)}\). We prescribe \(q_i=q_j\) whenever \(i,j \in P_l\) for \(l=1,2,\ldots,L\), ensuring that nodes sharing a base model also share a single compressed instance. Otherwise, assigning distinct compression schemes to nodes that originally share a single base model would split it into multiple separate instances in memory, which even inflates the total memory footprint.

\(\q\) should be optimized to maintain the task performance of the whole system possible while fulfilling the resource requirement. First, it is the joint optimization problem: a configuration \(\q\) is evaluated by the task performance of the complete workflow rather than individual nodes. We use \(\mathcal{Q}(\q)\) to denote its expected performance score on the target task distribution, where higher values indicate better performance. Second, we summarize that there are mainly two kinds of constraints:

\textbf{Memory}: \(\mathcal{M}(\q)\) denotes the memory cost of performing \(\q\) on the multi-agent system. Because all nodes share a global memory budget \(B_m\), allocating higher-capacity models to certain nodes constrains the memory available to the rest. Since \(\mathcal{M}(\q)\) is additive, the total memory of \(\q\) is decomposed as
\begin{equation}
\mathcal{M}(\q)=\sum\nolimits_{l=1}^L \sum\nolimits_{i\in P_l} \mathcal{M}(q_{i})/|P_l|,
\label{eq:memorysum}
\end{equation}
where \(\mathcal{M}(q_i)\) is the memory cost of performing \(q_i\) on the \(i\)-th agent. Since nodes within the same subset \(P_l\) that select identical compression schemes can share a single model instance in memory, Eq.~\eqref{eq:memorysum} ensures that the identical agent is only counted once.  

\textbf{Computational Complexity}: \(\mathcal{C}(\q)\) denotes the computational cost of executing \(\q\). Given an overall compute budget \(B_c\) across the workflow, spending more computation power at some agent nodes naturally limits what left to the others. Similarly, we have 
\begin{equation}
\mathcal{C}(\q)=\sum\nolimits_{l=1}^L \sum\nolimits_{i\in P_l} \mathcal{C}(q_{i}),
\label{eq:computationsum}
\end{equation}
where \(\mathcal(q_i)\) is the computation cost of performing \(q_i\) on the \(i\)-th agent. Since nodes within the same subset \(P_l\) that select identical compression schemes can share one model instance in computation, Eq.~\eqref{eq:computationsum} ensures that computational complexity of the identical agent is only counted once. 

Consequently, we formulate joint configuration selection as a constrained discrete optimization problem:
\begin{equation}
\max_{q_i\in T^{(i)}}\; \mathcal{Q}(\q) \quad\text{s.t.}\quad  \mathcal{M}(\q)\leq B_m,\quad   \mathcal{C}(\q)\leq B_c,
\label{eq:optimization}
\end{equation}
where \(B_m\) and \(B_c\) govern configuration feasibility, and \(\mathcal{Q}(\q)\) serves as the maximization objective, which measures the performance of the multi-agent system. As an initial step into system-level multi-agent compression, we focus on the memory constraint \(B_m\) as the first priority of deployment is to reduce the memory such that end devices can house. In practical multi-agent deployments, GPU memory typically constitutes the most immediate hard bottleneck—determining whether multiple models can be co-hosted at all—while the computational budget \(B_c\) can be seamlessly incorporated into the same framework in future work.

\textbf{Remark 1}. To the best of our knowledge, this framework establishes the first system-level compression methodology framework for multi-agent compression, shifting the paradigm from isolated model optimization to joint workflow-level resource allocation and demonstrating compression gains. However, Eqs.~\eqref{eq:memorysum}--\eqref{eq:computationsum} intentionally adopt a static, hardware-agnostic abstraction of resource costs rather than modeling dynamic runtime overhead (e.g., variable generation lengths or adaptive execution paths), ensuring that the resulting discrete optimization problem remains well-defined and tractable. Nevertheless, this static formulation provides a clean, extensible foundation upon which future dynamic or input-adaptive multi-agent compression schemes can be naturally built.

\subsection{Simplification and Optimization}

Now, our task is to efficiently solve the constrained discrete optimization problem in Eq.~\eqref{eq:optimization} for any plug-and-play compression scheme. Three coupled challenges are identified that prevents us from efficiently and effectively solve Eq.~\eqref{eq:optimization}:  

\begin{itemize}
    \item \textbf{Combinatorially explosive search space.} The joint configuration space \(\Omega = T^{(1)}\times T^{(2)}\times\cdots \times T^{(N)} \approx K_{min}^N\), where $K_{min} \geq 2$ is the minimum number of compression schemes, grows exponentially with the number of workflow nodes. Meanwhile, evaluating a candidate \(\q\) requires compressing all agents and executing the multi-agent pipeline over a development set, making the optimization computationally expensive. Crucially, because errors propagate and interact nonlinearly across directed edges in \(G\), compressing a system of agents cannot be parallelized; if so, the difficulty of the giant search space can substantially be circumvented. Moreover, this problem is discrete, which cannot be solved by gradient descent. 

    \item \textbf{Tightly coupled resource constraints and costly infeasible trials.} Because all nodes share a global memory budget \(B_m\), with cross-node instance sharing accounted for via Eq.~\eqref{eq:memorysum}, naive sampling frequently proposes over-budget configurations. Attempting to load or execute infeasible configurations wastes substantial GPU time and risks out-of-memory failures, whereas simply discarding them strips the optimizer of valuable structural information about where the feasible boundary lies. 

    \item \textbf{Compounding workflow stochasticity and selection bias.} Unlike deterministic neural networks, LLM-based multi-agent workflows exhibit inherent generation randomness that compounds across sequential and parallel agent calls. Consequently, evaluating a configuration on only a few fixed seeds yields a noisy estimate of \(\mathcal{Q}(\q)\), creating a risk of selection bias, \textit{i.e.}, choosing a configuration that overfits to lucky draws. Conversely, running every search proposal across many seeds is prohibitively expensive. 
\end{itemize}

To address Challenges 1--3 simultaneously, we propose \textbf{CAMP}, an efficient \textbf{C}onstraint-\textbf{A}ware \textbf{M}ulti-Agent Com\textbf{P}ression framework based on offline resource lookup, a constraint-aware rank-surrogate search, and fresh random seed reevaluation. \texttt{CAMP} first decouples feasibility checking from workflow execution via offline resource lookup, then navigates the discrete space using a constraint-aware preference-ranking surrogate sampler, and lastly mitigates workflow stochasticity through a fresh random seed reevaluation protocol (Challenge 3). Below, we detail \textbf{CAMP} three operational stages in Figure~\ref{fig:overview} and Algorithm~\ref{alg:MASC}.

\textit{Candidate Preparation and Resource Lookup} (Challenges 1\&2).
In a multi-agent system, for the $i$-th node \(i \in \{1, \ldots, N\}\), \texttt{CAMP} prepares a set consisting of compressed model variants (including the uncompressed option), each resulting from a compression scheme in \(T^{(i)}\). All variants are with frozen weights and an identical input--output interface so that they can be substituted without altering workflow topology, prompts, or communication edges. \texttt{CAMP} then precomputes the per-instance memory cost \(\mathcal{M}(q_i)\) for every candidate \(q_i \in T^{(i)}\) and stores these entries in a lightweight lookup table. Enforcing the sharing rule (\(q_i = q_j\) for \(i, j \in P_l\)), evaluating if the system-level memory cost \(\mathcal{M}(\q)\) of any proposed configuration \(\q \in \Omega\) fulfills the budget can be done via Eq.~\eqref{eq:memorysum} at negligible cost and without loading models onto GPUs. Moreover, pre-building these modular variants enables rapid, plug-and-play assembly of candidate multi-agent systems and substantially reduces the time for a system producing a response.

\textit{Constraint-Aware Rank-Surrogate Search} (Challenges 1\&2).
To navigate the combinatorial space under tight memory constraints, \texttt{CAMP} couples an offline, sharing-aware memory gate with a preference-ranking surrogate sampler, as shown in Algorithm~\ref{alg:MASC}. Among the plethora of discrete optimization methods, we adopt this preference-ranking surrogate design for two main reasons:
\begin{enumerate}
    \item \textbf{Rationale for a sampler-based solver.} End-to-end workflow accuracy \(\mathcal{Q}(\q)\) is an expensive, non-differentiable black-box objective governed by non-additive inter-agent interactions. This rules out direct gradient-based optimization over \(\q\), exact solvers (e.g., integer linear programming) that require closed-form objectives, and exhaustive enumeration over the combinatorially large space. A sequential sampler-based solver instead learns from past evaluations to guide search under a tight evaluation budget \(E_{\max}\), and naturally allows each proposed configuration to be screened by our offline memory gate before any GPU execution.

    \item \textbf{Rationale for a joint preference-ranking surrogate.}
Workflow scores can vary across execution seeds, making their
absolute values difficult to predict from a limited number of
evaluations. Since the search only needs to identify promising
configurations, \texttt{CAMP} learns their relative preferences
using normalized ranks. The surrogate takes the complete
configuration as input, allowing it to model how the effect of
compressing one node depends on the assignments at other nodes.
We use a lightweight MLP to limit overfitting under the evaluation
budget \(E_{\max}\), and apply temperature-scaled Softmax sampling
to balance exploitation of promising configurations with
continued exploration.
\end{enumerate}

Specifically, \texttt{CAMP} wraps a gate-agnostic preference-ranking surrogate inside the offline memory gate: the surrogate converts scored feasible trials into normalized preference ranks, scores unseen candidates via a lightweight joint model, and proposes the next configuration through temperature-scaled Softmax sampling.

At the start of optimization, \(\mathcal{H}\) is initialized by sampling \(n_{\mathrm{init}}\) scored feasible configurations uniformly at random under a fixed random seed. In search, \texttt{CAMP} maintains a trial history \(\mathcal{H}\) of scored feasible trials, each represented by a tuple \((\q, s, \mu)\), where \(\q = (q_1, \ldots, q_N)\) independently assigns one compression scheme \(q_i \in T^{(i)}\) to the $i$-th node, $s$ is the task score, and \(\mu(\q) = \mathcal{M}(\q) - B_m\) is the memory violation. Nodes using both the same base model and the same assigned scheme share a single loaded instance in GPU memory. Also, computing \(\mu(\q) = \mathcal{M}(\q) - B_m\) offline for this case is dynamic. To seed \(\mathcal{H}\), the first \(n_{\mathrm{init}}\) configurations are sampled uniformly at random. For every proposed \(\q\), \texttt{CAMP} checks \(\mu(\q)\) offline and records its task score \(s(\q)\) as
\begin{equation}
s(\q) =
\begin{cases}
0, & \text{if } \mu(\q) > 0 \quad \text{(over-budget: skip GPU execution)}, \\
\widehat{\mathcal{Q}}(\q), & \text{if } \mu(\q) \le 0 \quad \text{(feasible: cache hit or dev-set evaluation)},
\end{cases}
\label{eq:tpe-feedback}
\end{equation}
where \(\widehat{\mathcal{Q}}(\q)\) is the development-set accuracy equally weighted across datasets and averaged over a fixed set of execution seeds. Only within-budget $\q$ are added to \(\mathcal{H}_{\mathrm{feas}}\) and used to fit the surrogate. Because an over-budget $\q$ consumes neither GPU time nor the evaluation budget \(E_{\max}\), it is logged as \((\q, 0, \mu(\q))\)—excluded from the surrogate's design matrix and startup count, and retained solely for proposal deduplication.

After startup, the preference-ranking surrogate generates each next configuration \(\q_{\mathrm{next}}\) from \(\mathcal{H}\) in three steps:
\begin{enumerate}
    \item \textbf{Preference ranking.}
All feasible trials in $\mathcal{H}$ are ranked by their
task scores $s$ in descending order. When two trials achieve
the same task score, the one with a smaller $\mu$ (i.e.,
a larger memory margin) is preferred. Formally, we define
the pairwise preference relation $\succ$ as
\begin{equation}
\begin{aligned}
&(\q_a, s_a, \mu_a) \succ (\q_b, s_b, \mu_b) \\
&\iff s_a > s_b
\;\text{or}\;
(s_a = s_b \;\text{and}\; \mu_a < \mu_b).
\end{aligned}
\label{eq:tpe-rank}
\end{equation}

    \item \textbf{Preference modeling.} Using the ranking induced by $\succ$, we assign each historical trial $\q^{(k)} \in \mathcal{H}$ a normalized preference label $r(\q^{(k)}) = 1 - \frac{\mathrm{rank}(\q^{(k)}) - 1}{\max(|\mathcal{H}| - 1,\, 1)} \in [0, 1]$ with rank $1$ being best. Each configuration is mapped to an ordinal precision vector $\phi(\q) \in [0, 1]^N$ to avoid high-dimensional one-hot overfitting under tight budgets. We then refit a lightweight two-layer MLP regressor $f_\theta(\q)$ from scratch at each iteration by minimizing the $L_2$-regularized MSE loss:
    \begin{equation}
    \mathcal{L}(\theta) = \frac{1}{|\mathcal{H}|} \sum_{\q^{(k)} \in \mathcal{H}} \big(f_\theta(\q^{(k)}) - r(\q^{(k)})\big)^2 + \lambda \|\theta\|_2^2.
    \label{eq:mlp-loss}
    \end{equation}

    \item \textbf{Preference-guided sampling.} We construct a deduplicated candidate pool $\mathcal{S} = \{\q^{(1)}, \ldots, \q^{(n_s)}\}$ combining local mutations of top-ranked configurations (exploitation) with uniform random unseen configurations (exploration). We then convert the predicted preferences into a Softmax sampling distribution with temperature $\tau > 0$:
    \begin{equation}
    P_\theta(\q) = \frac{\exp\!\big(f_\theta(\q) / \tau\big)}{\sum_{\q' \in \mathcal{S}} \exp\!\big(f_\theta(\q') / \tau\big)}, \qquad \q_{\mathrm{next}} \sim P_\theta(\q).
    \label{eq:softmax-proposal}
    \end{equation}
    Configurations predicted to rank higher receive larger $f_\theta(\q)$ and are sampled with higher probability, while the non-zero tail prevents premature lock-in.
\end{enumerate}

\noindent\textbf{Factorized approximation under tight budgets.}
Because \texttt{CAMP} decouples the offline memory gate from the search kernel, the joint surrogate $f_\theta(\q)$ can be swapped for a lower-variance factorized backend when the number of agents $N$ is large relative to the evaluation budget $E_{\max}$ and $\mathcal{H}$ becomes too sparse for reliable joint fitting. Specifically, \texttt{CAMP} admits a per-node independent Tree-structured Parzen Estimator (TPE)~\citep{bergstra2011algorithms,akiba2019optuna}, which splits ranked trials into a preferred and a remaining group to estimate per-node densities $\ell_i(q_i)$ and $g_i(q_i)$, favoring configurations with a high product ratio $\prod_{i=1}^{N} \ell_i(q_i)/g_i(q_i)$. Crucially, this factorized proposal does \emph{not} assume that the black-box agents act independently: every trial is still screened under the shared-memory constraint and evaluated holistically by end-to-end workflow accuracy, so cross-agent effects are implicitly reflected in each node's marginal statistics and corrected in subsequent iterations.

\textit{Fresh-Seed Reevaluation and Memory-Aware Selection} (Challenge 3).
Here, we need to counter compounding workflow stochasticity and selection bias without inflating search cost. \texttt{CAMP} conducts an additional small-scale exploration after the search is over. Specifically, instead of directly using the searched configuration, \texttt{CAMP} relaxes to \(R\) distinct feasible configurations with the top-\(R\) highest search scores recorded throughout the search and reevaluates them on the same development set using a shared set of fresh execution seeds, following the same equal-weight dataset and seed averaging protocol. Then, \texttt{CAMP} retains all shortlisted candidates whose reevaluation scores lie within a predefined near-tie tolerance $\epsilon$ of the highest reevaluation score, and selects the candidate $\q$ with the lowest memory cost \(\mathcal{M}\).

\textbf{Remark 2.}
Because the configuration space \(\Omega\) is purely discrete, Eq.~\eqref{eq:optimization} does not promise classical convergence. Moreover, the practical evaluation limit \(E_{\max}\) is far smaller than the configuration space size \(|\Omega|\), rendering asymptotic convergence infeasible. Rather than pursuing formal convergence, \texttt{CAMP} operates as a budget-constrained search optimization aiming at identifying the best feasible configuration \(\q^*\) within \(E_{\max}\).

\begin{algorithm}[t]
\caption{Constraint-Aware Rank-Surrogate Search in \texttt{CAMP}}
\label{alg:MASC}
\begin{algorithmic}[1]
\footnotesize
\Require workflow \(G\) with \(N\) nodes and candidate sets \(\{T^{(i)}\}_{i=1}^N\); sharing-aware memory lookup \(\mathcal{M}(\cdot)\) and budget \(B_m\)
\Require surrogate parameters: startup trials \(n_{\mathrm{init}}\), candidate pool size \(n_s\), temperature \(\tau\), regularization \(\lambda\); total budget \(E_{\max}\), validation reserve \(E_{\mathrm{val}}\), and per-step veto limit \(K_{\mathrm{veto}}\)
\Ensure feasible trial pool \(\mathcal{H}_{\mathrm{feas}}\) for fresh-seed reevaluation
\State initialize scored history \(\mathcal{H} \gets \emptyset\), feasible pool \(\mathcal{H}_{\mathrm{feas}} \gets \emptyset\), exclude set \(\mathcal{E} \gets \emptyset\), cache \(\mathcal{A} \gets \emptyset\), counter \(e \gets 0\)
\State \(E_{\mathrm{search}} \gets E_{\max} - E_{\mathrm{val}}\) \Comment{reserve \(E_{\mathrm{val}}\) evaluations for finalist reevaluation}
\While{\(e < E_{\mathrm{search}}\)}
    \If{\(|\mathcal{H}| \ge n_{\mathrm{init}}\) \textbf{and} \(\mathcal{H}\) changed} \Comment{\textit{Surrogate fit (skipped across vetoes)}}
        \State rank all \((\q', s', \mu') \in \mathcal{H}\) via Eq.~\eqref{eq:tpe-rank} and assign \(r(\q') = 1 - \frac{\mathrm{rank}(\q') - 1}{\max(|\mathcal{H}| - 1,\, 1)}\)
        \State refit two-layer MLP \(f_\theta\) on \(\{(\phi(\q'), r(\q'))\}_{\q' \in \mathcal{H}}\) via Eq.~\eqref{eq:mlp-loss}
    \EndIf
    \State \(v \gets 0\), \(\mathrm{accepted} \gets \mathrm{False}\)
    \While{\(v < K_{\mathrm{veto}}\) \textbf{and not} \(\mathrm{accepted}\)} \Comment{\textit{Outer shell: offline memory gate}}
        \If{\(|\mathcal{H}| < n_{\mathrm{init}}\)} \Comment{\textit{Inner kernel: gate-agnostic proposal}}
            \State sample unseen \(\q \notin \mathcal{E}\) uniformly from \(\prod_{i=1}^N T^{(i)}\) \Comment{startup phase}
        \Else
            \State build unseen pool \(\mathcal{S}\) (\(1 \le |\mathcal{S}| \le n_s, \mathcal{S} \cap \mathcal{E} = \emptyset\)): up to 50\% local mutations of top-3 trials in \(\mathcal{H}\) (backfilled uniformly) + uniform random
            \State sample \(\q \sim P_\theta(\cdot)\) over \(\mathcal{S}\) via Eq.~\eqref{eq:softmax-proposal}
        \EndIf
        \State compute \(\mathcal{M}(\q)\) via Eq.~\eqref{eq:memorysum} and \(\mu \gets \mathcal{M}(\q) - B_m\) \Comment{offline lookup}
        \If{\(\mu > 0\)}
            \State \(\mathcal{E} \gets \mathcal{E} \cup \{\q\}\); \(v \gets v + 1\) \Comment{veto: dedup-only rejected feedback, excluded from \(\mathcal{H}\)}
        \Else
            \State \(\mathrm{accepted} \gets \mathrm{True}\)
        \EndIf
    \EndWhile
    \If{\textbf{not} \(\mathrm{accepted}\)}
        \State log escaped proposal as a zero-cost rejected trial; \textbf{continue} \Comment{escape hatch}
    \EndIf
    \If{\(\q \in \mathcal{A}\)} \Comment{\textit{Development-set evaluation \& logging}}
        \State \(s \gets \mathcal{A}[\q]\) \Comment{cache hit: zero evaluation cost}
    \Else
        \State evaluate \(s \gets \widehat{\mathcal{Q}}(\q)\) on development set; \(\mathcal{A}[\q] \gets s\); \(e \gets e + 1\)
    \EndIf
    \State \(\mathcal{H} \gets \mathcal{H} \cup \{(\q, s, \mu)\}\); \(\mathcal{H}_{\mathrm{feas}} \gets \mathcal{H}_{\mathrm{feas}} \cup \{(\q, \mathcal{M}(\q), s)\}\); \(\mathcal{E} \gets \mathcal{E} \cup \{\q\}\)
\EndWhile
\State \Return \(\mathcal{H}_{\mathrm{feas}}\)
\end{algorithmic}
\end{algorithm}

%% file: sections/4_experiments.tex
\section{Experiments}
\providecommand{\q}{\mathbf{q}}

We empirically evaluate \texttt{CAMP} to determine how much GPU memory system-level compression can save at deployment and how the resulting configurations affect end-to-end accuracy. After detailing our experimental setup (Section~\ref{sec:setup}), we present proof-of-concept experiments showing that both node-level and intra-layer sensitivities depend on the surrounding workflow and task, and that a multi-agent system can remain accurate even when an individual node fails (Section~\ref{sec:poc}). All these results justify why system-level compression is necessary. We then report our main results on \texttt{target10}, comparing \texttt{CAMP} against uniform-precision and greedy baselines, tracing its search trajectory, and validating its design choices across memory budgets (Section~\ref{sec:joint}). Finally, we test a simpler search kernel for \texttt{CAMP} on \texttt{target10} by replacing Rank-MLP with factorized TPE (Section~\ref{sec:catpe}).

\subsection{Experiment setup}
\label{sec:setup}

\begin{figure}[t]
\centering
\includegraphics[width=\linewidth]{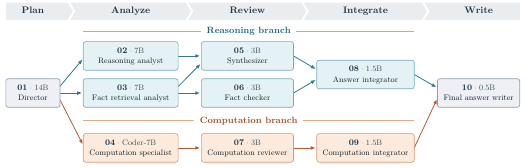}
\caption{\textbf{The \texttt{target10} workflow.}
Each node shows its identifier, model size, and role. The entries
of a configuration vector follow the node identifiers from 1 to 10.}
\label{fig:workflow}
\Description{The director sends the plan to Node 2, Node 3, and Node 4.
Node 2 and Node 3 feed Node 5. Node 3 also feeds Node 6, and Node 4
feeds Node 7. Node 5 and Node 6 feed integrator 8, and Node 7 feeds
integrator 9. Both integrators send their outputs to the writer.}
\end{figure}

\paragraph{Workflow and task.}
As Figure~\ref{fig:workflow} shows, our main workflow: \texttt{target10} has 10 nodes and 12 directed
edges. Each node calls 1 model. Every task
visits all 10 nodes, and the longest path spans 5 nodes. Hereafter, we use a node and a model interchangeably, since we consider a model in the setting of the multi-agent system. The 14B director (Node~1) sends a plan to 2 7B analysts and a Coder-7B
specialist (Node~2--Node~4). There are 3 3B nodes processing their outputs
(Node~5--Node~7) and 2 1.5B integrators (Node~8 and Node~9) passing their
results to a 0.5B writer (Node~10). All 6 base models belong
to the Qwen2.5 Instruct family~\citep{qwen2.5,qwen2.5-coder}: Qwen2.5-14B-Instruct (Node~1),
Qwen2.5-7B-Instruct (Node~2--Node~3), Qwen2.5-Coder-7B-Instruct~\citep{qwen2.5-coder} (Node~4),
Qwen2.5-3B-Instruct (Node~5--Node~7), Qwen2.5-1.5B-Instruct (Node~8--Node~9), and
Qwen2.5-0.5B-Instruct (Node~10). We configure models resultant from different compression setups at each
node while keeping the graph, prompts, and execution rules intact. Nodes assigned the same base model and compression format share a single loaded model instance without repetition.

The mathematics suite covers mathematical reasoning on
GSM8K~\citep{cobbe2021gsm8k} and sequential arithmetic on
\texttt{arithchain}. For each execution seed, we compute the average accuracy over 2
datasets. Each dataset contributes
50 development and 100 held-out test tasks. No prompt occurs
in both splits. The 100 development tasks in 2 datasets support sensitivity
measurements, search, and finalist re-evaluation. We fit the
surrogate to the ranks derived from development scores and use
the 200 test tasks only after fixing the final configurations. In addition, we use StrategyQA~\citep{geva2021strategyqa} to test whether node sensitivities transfer across tasks.

Each \texttt{arithchain} task asks for the final integer resulting from a sequence of arithmetic operations. On tasks with 4 to 7 operations, the BF16 workflow achieves \(99.3\%\) accuracy, leaving little headroom to differentiate among compression configurations. We therefore use 8 to 14 operations. Specifically, for task index \(i\) in each split, we set the number of operations to \(L=8+(i\bmod 7)\) and draw the initial value \(x_0\) uniformly from \(\{2,\ldots,30\}\). At each step, we sample an operator from addition, subtraction, and multiplication with equal probability, drawing operands uniformly from \(\{2,\ldots,19\}\) for addition and subtraction, and from \(\{2,\ldots,9\}\) for multiplication. We compute the ground-truth answer symbolically and parse the model's prediction using the GSM8K answer extractor; a response is counted as correct if it matches the ground truth exactly. Below is an example \texttt{arithchain} task with 8 operations:

\begin{quote}\small
\noindent\textbf{Prompt:} Start with the number 3. Step 1: multiply by 8. Step 2: multiply by 6. Step 3: add 11. Step 4: add 17. Step 5: add 13. Step 6: add 6. Step 7: subtract 3. Step 8: multiply by 5. What is the final number?

\noindent\textbf{Ground truth:} 940.
\end{quote}

\paragraph{Model versions and inference backends.}
The main search offers 4 versions of each base model.
We keep the original BF16 weights or quantize them using symmetric
GPTQ~\citep{frantar2023gptq} for INT8 (W8A16), AWQ~\citep{lin2024awq} with zero points for INT4 (W4A16, GEMM),
or symmetric packed quantization with \texttt{compressed-tensors}
for INT3 (W3A16). All 3 quantizers adopt group-wise weight quantization with a group size of 128, assigning independent quantization parameters to every 128 consecutive weights. 
INT3 retains the unquantized (BF16) language model head.
Hugging Face and vLLM load the same weights for each version.
For INT3, Hugging Face uses GPTQModel or \texttt{compressed-tensors}
kernels, and vLLM uses native or Humming kernels. We also run a search with Birkhoff~\citep{fan2025compresssam} as the fifth option
(Section~\ref{sec:joint}), which is a novel method. The Birkhoff format compresses linear-layer weights into a compact representation by the irrational winding, whose idea is a low-dimensional trajectory can fill a high-dimensional space. The compact representation is saved in packed \texttt{safetensors} files.
At inference time, a custom Triton kernel (for Hugging Face) and a fused
lookup-table GEMV (LUT-GEMV) plugin (for vLLM) compute directly on this
packed representation. We also evaluate the layer pruning strategy such as ShortGPT~\citep{men2025shortgpt}. However, we find that in this setting, the pruning strategy is significantly inferior to INT4 in terms of both memory saving and performance preservation. Therefore, we exclude pruning from the compression schemes. Please see the Supplementary Materials for details.

\paragraph{Memory budget.}
We set the memory budget to \(58.0\)~GiB---just below the
\(58.1\)~GiB warmed-static memory of All-INT4 measured across 3
independent deployment launches. We aim for the discovered joint compression scheme to outperform All-INT4.
During search, configurations are screened offline using a static cost table built from per-model deployment
measurements. The final
selected configuration is then verified with fresh end-to-end
deployment launches, reporting both the warmed-static memory and
observed task-phase peak. Development experiments use
different inference backends or execution batches, so we report
the All-BF16 reference for the corresponding experiment.

One evaluation scores a single configuration on the full
development suite across one set of execution seeds. Each run
is with no more than \(E_{\max}=50\) evaluations, reserving \(E_{\mathrm{val}}=3\)
for finalist re-evaluation and leaving up to \(E_{\mathrm{search}}=47\) for search.
Every run starts with an empty history: proposals rejected by
the memory check or repeated within the same run do not consume
budget. For fair comparison, each distinct feasible
configuration is counted once per run, even when its cached
score from an earlier run is reused to save computation.

\paragraph{Seeds and selection.} To ensure reliable selection, we separate search seeds from
execution seeds. Search seeds control configuration proposals,
whereas execution seeds control workflow runs. Each search first scores candidates on the development tasks using an
initial set of execution seeds, and then re-evaluates the top-3
well-performing configurations on the same tasks with a disjoint set of fresh execution seeds. Finally, the held-out testing uses a separate, fixed set of execution seeds. 

\paragraph{Rank-MLP and search baselines.}
By default, \texttt{CAMP} warms up the search by evaluating
\(n_{\mathrm{init}}=10\) randomly-sampled feasible
configurations to build an initial search history
\(\mathcal{H}\). Afterward, whenever \(\mathcal{H}\) is updated, it refits a two-layer MLP
(24 hidden units) with AdamW and the \(L_2\) regularization to predict
preference scores for complete configurations. At each step,
\texttt{CAMP} creates a pool of up to \(n_s=64\) distinct candidates, where one half are local mutations of the 3 best configurations found
so far, and the other are sampled uniformly. It then selects the
next configuration by sampling from a softmax distribution over
an MLP's prediction scores with temperature \(\tau=0.15\). Each
step allows at most \(K_{\mathrm{veto}}=1{,}024\) rejected
proposals during candidate generation.

We also evaluate a search method based on a factorized tree-structured Parzen estimator (TPE,~\citep{bergstra2011algorithms,akiba2019optuna}). Unlike Rank-MLP, which scores complete configurations jointly, factorized TPE scores each node separately. For each node, it tracks which versions appear more often in high-scoring runs than in low-scoring ones, and favors configurations whose nodes are with higher scores. Because \texttt{CAMP} decouples the search kernel from the offline memory check, we directly equip factorized TPE with this check, yielding Constraint-Aware TPE (CA-TPE).

\subsection{Proof-of-concept Experiments}
\label{sec:poc}

Here, we conduct proof-of-concept experiments to show that our idea of system-level compression is plausible. First, we show that the benchmark we construct makes sense. Then, we show that in a system, the sensitivity of a node to a compression is no longer an intrinsic property of a model. When other nodes in a system are compressed, the sensitivity of uncompressed nodes changes accordingly. Furthermore, surprisingly, we find that the intra-layer sensitivity to compression within a model is different when a model is put into different environments such as in isolation and in a system. The reason why this observation is interesting is that the layer's sensitivity to compression is long believed as an intrinsic property, yet our observation shows it is related to the environment a model operates in. To the best of our knowledge, it is the first time that this kind of phenomenon was reported. Lastly, we demonstrate that a system can still generate correct answers even though certain nodes fail severely.

\paragraph{Multi-agent system versus a single large model.}
Before compressing \texttt{target10}, we verify that the multi-agent
workflow outperforms its largest standalone component,
Qwen2.5-14B-Instruct, on the development split
(Table~\ref{tab:singleagent}). This verification serves two purposes. First, it establishes that the multi-agent system \texttt{target10} we intend to compress is itself a valid and effective system, confirming that the collaboration among agents yields genuine gains beyond what any single model provides. Second, it validates the meaningfulness of the benchmark construction. Since the multi-agent workflow demonstrably surpasses its largest standalone component on this benchmark, the benchmark is capable of distinguishing a genuinely effective multi-agent system from its single-agent counterpart, and thus provides a sound basis for evaluating the compression target.

We evaluate the 14B model with
zero-shot chain-of-thought prompting (CoT, \(T=0\)) and
self-consistency (SC, \(k=10\), \(T=0.7\)), where SC generates 10 sampled responses per task to match 10 model calls of a single workflow execution. The BF16 workflow outperforms both single-model baselines by a clear margin: it exceeds CoT by \(27.3\%\) on GSM8K and \(16.7\%\) on \texttt{arithchain}, and
still leads SC by \(11.3\%\) and \(12.7\%\) under the same call
budget. One reason for this gain is that the workflow splits reasoning across 10 calls, whereas single-call CoT hits the 256-token output limit in 208 of 300 runs. Thus, we conclude that the benchmark we construct is reasonable.

\begin{table}[t]
\centering\small
\caption{\textbf{Development accuracy of the BF16 workflow and its 14B
component on its own.} Each dataset contains 50 tasks, each evaluated 3 times with 3 different execution seeds. Brackets give 95\% confidence intervals
for the single-model means. The workflow row gives the mean and
standard deviation (SD) across seeds. The last 2 rows subtract
each baseline from the workflow accuracy in percentage points.
Bold-faced and underlined values mark the highest and second-highest
accuracy in each column.}
\label{tab:singleagent}
\tabsetup
\setlength{\tabcolsep}{3.6pt}
\begin{tabular}{lcc}
\toprule
\rowcolor{TabHeaderBg}
\textbf{Method} & \textbf{GSM8K (\%) $\uparrow$} & \textbf{arithchain (\%) $\uparrow$} \\
\midrule
Single-agent CoT (14B, $T=0$) & 58.7 \,[50.7, 66.7] & 20.0 \,[14.0, 26.7] \\
Single-agent SC (14B, $k=10$) & \underline{74.7} \,[67.3, 81.3] & \underline{24.0} \,[17.3, 30.7] \\
\rowcolor{TabGroupBg}
All-BF16 (\texttt{target10}) & \textbf{86.0 $\pm$ 4.0} & \textbf{36.7 $\pm$ 1.2} \\
\midrule
$\Delta$ vs.\ Single-agent CoT & \dinc{+27.3} & \dinc{+16.7} \\
$\Delta$ vs.\ Single-agent SC & \dinc{+11.3} & \dinc{+12.7} \\
\bottomrule
\end{tabular}
\end{table}

\begin{figure*}[h!]
\centering
\includegraphics[width=0.9\linewidth]{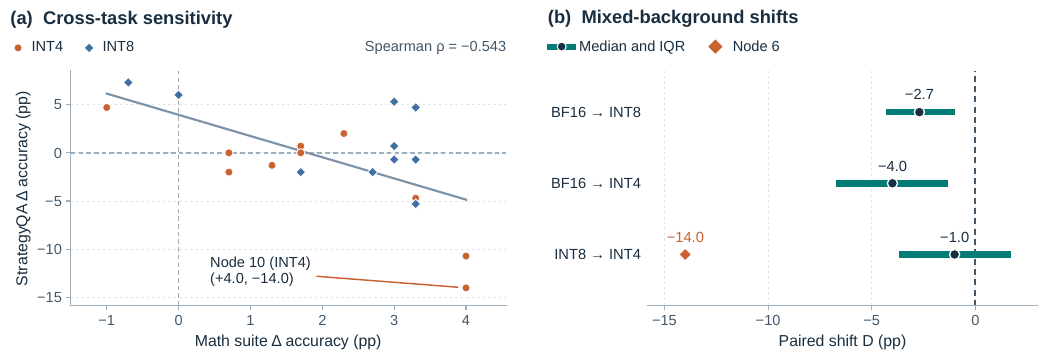}
\caption{\textbf{Local measurements and workflow accuracy.}
\textbf{(a)} Each point gives the change from All-BF16 for one
node and precision on the mathematics suite and StrategyQA.
\textbf{(b)} For each precision transition, points and bars show
the median and interquartile range of the effect with a mixed
background minus the effect with a BF16 background. The diamond
marks one comparison at Node~6.}
\label{fig:diagnostics}
\Description{Across 20 changes, the rank correlation between tasks is minus
0.543. The median shift is negative for all 3 precision
transitions. One change at Node 6 shifts by minus 14.0 percentage
points.}
\end{figure*}

\paragraph{Sensitivity dependence on other nodes.}
A node's sensitivity to compression changes when other nodes in the workflow
are also compressed. To measure this interaction, we compare the accuracy
impact of the same single-node compression step (BF16~\(\rightarrow\)~INT8,
BF16~\(\rightarrow\)~INT4, or INT8~\(\rightarrow\)~INT4) under two backgrounds: an isolated
All-BF16 background (\(\Delta_{\mathrm{BF16}}\)), where all other 9 nodes
remain uncompressed, and a mixed-precision background
(\(\Delta_{\mathrm{mixed}}\)), obtained from \(4{,}841\) pairs of
configurations (out of \(1{,}900\) distinct evaluations) that are identical at
nine nodes and differ only by that precision step at the tenth. If nodes act
independently, the difference
\(D = \Delta_{\mathrm{mixed}} - \Delta_{\mathrm{BF16}}\) would center near
zero. Instead, the median \(D\) is negative across all three steps---\(-2.7\%\)
for BF16~\(\rightarrow\)~INT8, \(-4.0\%\) for BF16~\(\rightarrow\)~INT4, and \(-1.0\%\) for
INT8~\(\rightarrow\)~INT4 (Figure~\ref{fig:diagnostics}(b))---showing that compressing a
node consistently hurts more (or helps less) inside a mixed-precision workflow
than single-node profiling predicts. In extreme cases, this interaction flips
the preferred precision altogether: at Node~6, compressing from INT8 to INT4
changes accuracy by \(+4.7\%\) when all other nodes use BF16
(\(\Delta_{\mathrm{BF16}}\)), but by \(-9.3\%\) when most other nodes use
INT4 (\(\Delta_{\mathrm{mixed}}\))---a shift of \(D = -14.0\%\) that reverses
which precision performs better.

\begin{figure}[t]
\centering
\includegraphics[width=0.8\linewidth]{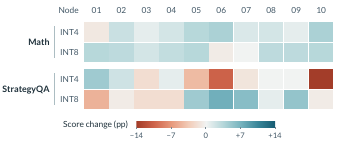}
\caption{\textbf{Per-node single-perturbation accuracy shifts by
task and precision.} Each cell shows the development accuracy
change (\%) relative to All-BF16 when only the indicated node
(Node~1--Node~10) is quantized to INT4 or INT8 while all other nodes
remain in BF16, split into the Math suite (top two rows) and
StrategyQA (bottom two rows). Teal indicates positive shifts and red indicates negative shifts (color scale capped at
\([-14,+14]\%\)).}
\label{fig:heatmap}
\Description{Heatmap of single-node quantization accuracy shifts
across 10 nodes for Math and StrategyQA at INT4 and INT8. Math
changes are small and mostly positive, whereas StrategyQA shows
much larger swings, with deep negative shifts at Node 10 INT4
(-14.0 pp) and Node 6 INT4 and strong positive shifts at Node 6
and Node 7 INT8.}
\end{figure}

\paragraph{A model's sensitivity is dependent on the task.} Across all 20
single-node perturbations from All-BF16 (10 nodes,
BF16~\(\rightarrow\)~INT8 and BF16~\(\rightarrow\)~INT4), accuracy changes on the Math suite and StrategyQA are
negatively correlated (Spearman \(\rho=-0.543\),
Figure~\ref{fig:diagnostics}(a)). For example, quantizing Node~10
to INT4 shows a \(+4.0\%\) shift on Math alongside a
\(-14.0\%\) drop on StrategyQA. Figure~\ref{fig:heatmap} breaks
down these shifts by node, precision, and task: Math shows only
small fluctuations, whereas StrategyQA varies widely in both
directions. Even on the same node, BF16~\(\rightarrow\)~INT8 and
BF16~\(\rightarrow\)~INT4 can show opposite-signed shifts on
StrategyQA (e.g., Node~1 and Node~6). Thus,
a single isolated sensitivity score per node does not reliably
summarize quantization behavior across tasks.

\paragraph{Intra-layer sensitivity is dependent on the environment.} Here, we compare the intra-layer sensitivity in isolation and in a system. We divide the 1.5B model's 28 layers into seven consecutive blocks of
four, indexed from zero. We quantize one block at a time to INT4 and
keep all other weights in BF16. In isolation, the model answers each
question directly. In \texttt{target10}, we apply the same intervention
at a single node and score the workflow's final answer. We measure
sensitivity as the accuracy loss relative to
each setting's BF16 baseline.

\begin{figure}[t]
  \centering
  \includegraphics[width=0.9\linewidth]{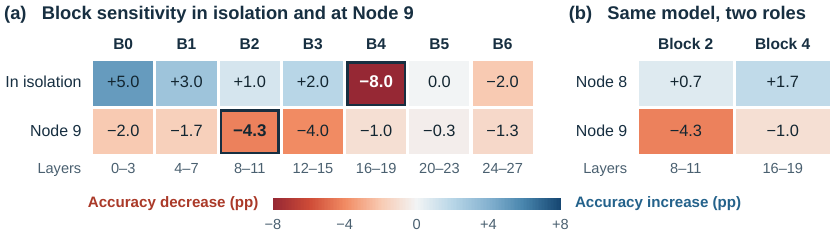}
  \caption{\textbf{INT4 sensitivity of the 1.5B model.}
  Both panels show accuracy loss relative to BF16 in percentage points.
  Blue indicates a gain and red a loss.
  (a)~Outlines mark the largest loss in each row across the six paired blocks.
  (b)~We quantize Block~2 and Block~4 at Node~8 and Node~9.}
  \ifdefined\Description
    \Description{Two heatmaps compare INT4 accuracy losses.
    The largest observed loss shifts from Block 4 in isolation (8.0 points)
    to Block 2 at Node 9 (4.3 points). Quantizing Block 4 or the whole model
    increases accuracy at Node 8 and decreases it at Node 9.}
  \fi
  \label{fig:camp-block-sensitivity}
\end{figure}

Figure~\ref{fig:camp-block-sensitivity}(a) compares Blocks~0--5, 6
blocks with paired results for the isolated model and Node~9, which
integrates the computation branch.
In isolation, quantizing Block~4 (layers 16--19) causes the largest loss,
lowering accuracy from 38.0\% to 30.0\%. Quantizing Block~2 (layers 8--11)
instead raises accuracy by 1.0\%.
At Node~9, Block~2 yields the largest observed loss (4.3\%), just ahead
of Block~3 (4.0\%). Block~4 ranks fifth, with a loss of only 1.0\%.
For four of the six blocks (0, 1, 2, and~5), quantization raises
isolated accuracy but lowers workflow accuracy.

Furthermore, we examine the intra-layer sensitivity of the same base model if the model performs different roles. In \texttt{target10}, Node~8 integrates the reasoning branch, while Node~9 is responsible for computation. Both use the same 1.5B model. Quantizing Block~2 raises workflow accuracy by 0.7\% at Node~8
and lowers it by 4.3\% at Node~9 and quantizing Block~4 raises workflow accuracy by 1.7\% at Node~8
and lowers it by 1.0\% at Node~9 (Figure~\ref{fig:camp-block-sensitivity}(b)).

\begin{figure}[h!]
\centering
\includegraphics[width=\linewidth]{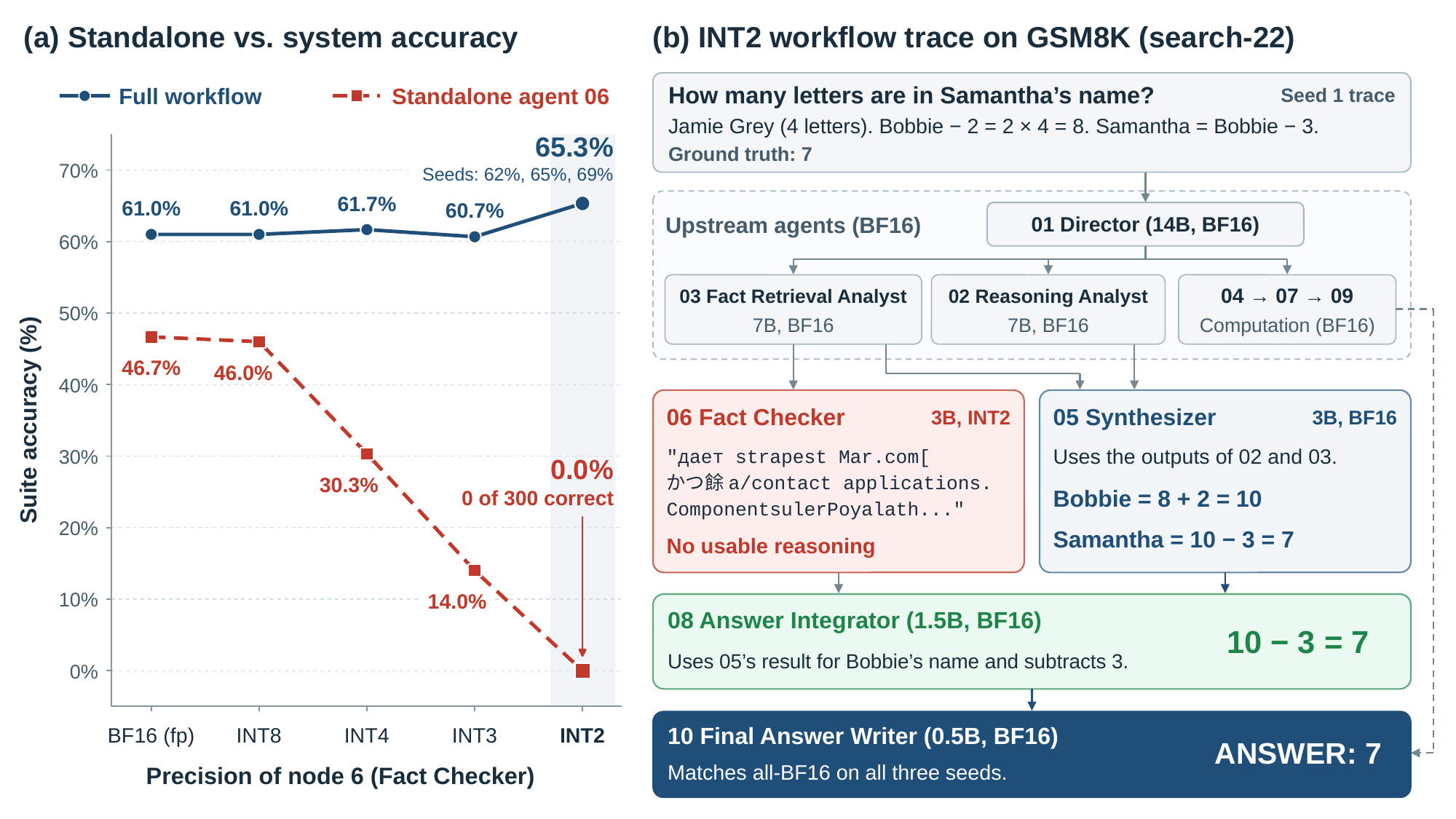}
\caption{\textbf{Changing the precision of the fact checker agent at Node~6.}
\textbf{(a)} Standalone and workflow accuracy as the fact checker agent
changes precision. All other nodes use BF16.
\textbf{(b)} In the seed~1 trace for GSM8K task \texttt{search-22},
Node~8 receives a correct calculation from Node~5 and an unusable
response from the INT2 fact checker agent.}
\label{fig:case_study}
\Description{The INT2 fact checker gives no correct answers in 300 standalone attempts.
The workflow scores 65.3 percent. In the example, Node 5 computes
Bobbie's name length as 10. The integrator subtracts 3 and obtains
7. The workflow answers correctly on all 3 seeds.}
\end{figure}

\paragraph{A correct answer despite a failed fact checker.}
Here, we show that a system can still generate correct answers even if one node fails. We quantize the fact checker at
Node~6 to INT2 and keep all other nodes at BF16. The fact checker's
standalone accuracy drops from \(46.7\%\) to \(0\%\) across 300
attempts. The full workflow scores \(61.0\%\) with the BF16
fact checker and \(65.3\%\) with the INT2 fact checker
in Figure~\ref{fig:case_study}(a). The trace for GSM8K development example \texttt{search-22} shows
one way the workflow can still succeed in Figure~\ref{fig:case_study}(b).
The INT2 fact checker produces incoherent text. On a parallel branch,
Node~5 correctly computes that Bobbie's name has 10 letters.
Node~8 uses that result to infer that Samantha's name has
\(10-3=7\) letters. The workflow answers correctly on all 3
tests from different random seeds.

\subsection{Main Experiment}
\label{sec:joint}

\paragraph{Compression performance.}
Four-version \texttt{CAMP} (\(\q^*\)) achieves
\(63.4\%\) accuracy with \(57.0\)~GiB GPU memory under
vLLM (Table~\ref{tab:heldout}), where $\q^*= (3,3,3,3,4,4,4,16,16,8)$. Relative to All-BF16
(\(58.4\%\), \(108.9\)~GiB), this saves \(47.7\%\) of GPU memory
and improves accuracy by \(5.0\%\). Accuracy increases
from \(40.2\%\) to \(49.6\%\) on \texttt{arithchain} and from
\(76.6\%\) to \(77.2\%\) on GSM8K. Among the uniform baselines, All-INT4 uses the least memory and
All-INT8 achieves the highest accuracy. \(\q^*\) uses
\(1.1\)~GiB less memory than All-INT4 and outperforms it by
\(13.0\%\). It also exceeds All-INT8 by \(4.2\%\). With Birkhoff
included in the candidate pool, \texttt{CAMP} selects
\(\q_{\mathrm{B}}^*=(3,3,3,3,4,4,4,\mathrm{B},\mathrm{B},8)\), achieving \(75.4\%\) accuracy on GSM8K and \(45.8\%\) accuracy on \texttt{arithchain} at
\(55.2\)~GiB GPU memory, which is slightly better in memory saving than \(\q^*\).

\begin{table*}[t]
\centering\small
\caption{\textbf{The accuracy and GPU memory on
\texttt{target10} with vLLM.} Each dataset contains 100 test tasks.
Dataset columns show means over execution seeds~201--205.
Memory is measured during
shared deployment. Percentages in the memory column are changes
from All-BF16. Bold and underlined values mark the best and
second-best results, including ties.}
\label{tab:heldout}
\tabsetup
\setlength{\tabcolsep}{3.6pt}
\begin{tabular}{lccc}
\toprule
\rowcolor{TabHeaderBg}
\textbf{Configuration} & \textbf{VRAM (GiB) $\downarrow$} & \textbf{GSM8K (\%) $\uparrow$} & \textbf{arithchain (\%) $\uparrow$}  \\
\midrule
\rowcolor{TabGroupBg}
All-BF16 & 108.9 & \underline{76.6} & 40.2 \\
All-INT8 & 68.4 \ddec{-37.2\%} & \underline{76.6} & 41.8 \\
All-INT4 & 58.1 \ddec{-46.6\%} & 68.2 & 32.6  \\
\rowcolor{OursRowBg}
\texttt{CAMP} (four precisions) & \underline{57.0} \ddec{-47.7\%} & \textbf{77.2} & \textbf{49.6} \\
\rowcolor{OursRowBg}
\texttt{CAMP} (+Birkhoff) & \textbf{55.2} \ddec{-49.3\%} & 75.4 & \underline{45.8} \\
\bottomrule
\end{tabular}
\end{table*}

\begin{figure}[t]
\centering
\includegraphics[width=0.75\linewidth]{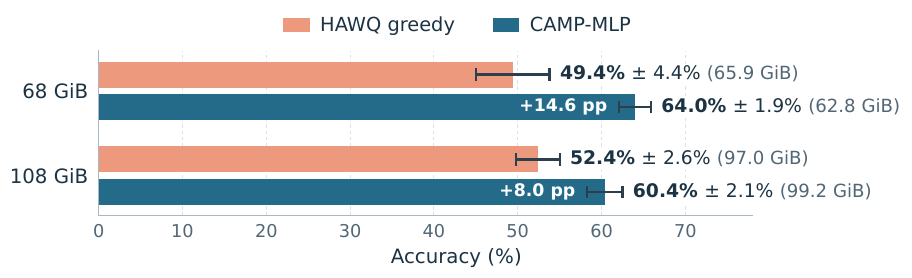}
\caption{\textbf{\texttt{CAMP} vs.\ HAWQ greedy allocation at \(68\)~GiB and \(108\)~GiB.} Horizontal bars report mean accuracy on development set along with actual shared GPU memory usage.
}
\label{fig:camp_vs_greedy}
\Description{Horizontal grouped bar chart comparing HAWQ greedy and CAMP-MLP at 68 GiB and 108 GiB budgets. At 68 GiB, CAMP-MLP achieves 64.0 percent using 62.8 GiB versus 49.4 percent using 65.9 GiB for HAWQ greedy. At 108 GiB, CAMP-MLP reaches 60.4 percent using 99.2 GiB versus 52.4 percent using 97.0 GiB for HAWQ greedy.}
\end{figure}

\paragraph{\texttt{CAMP} vs.\ greedy search.} We also compare \texttt{CAMP} with the greedy search method. We evaluate a HAWQ~\citep{dong2019hawq}-style greedy allocation that starts from All-INT4 and repeatedly chooses the affordable upgrade with the largest standalone gain per additional GiB. \texttt{CAMP} instead scores complete workflows under shared-memory accounting.
At \(68\)~GiB, the greedy allocation scores \(49.4\%\) (\(65.9\)~GiB used) on fresh seeds, compared with \(64.0\%\) (\(62.8\)~GiB used) for \texttt{CAMP} (Figure~\ref{fig:camp_vs_greedy})---a gain of \(+14.6\%\) while using \(3.1\)~GiB less memory. At \(108\)~GiB, the greedy allocation scores \(52.4\%\) (\(97.0\)~GiB used), whereas \texttt{CAMP} reaches \(60.4\%\) (\(99.2\)~GiB used).
Even at the larger budget, the greedy allocation trails \texttt{CAMP} by at least \(8.0\%\).

\begin{figure*}[t]
  \centering
  \includegraphics[width=\linewidth]{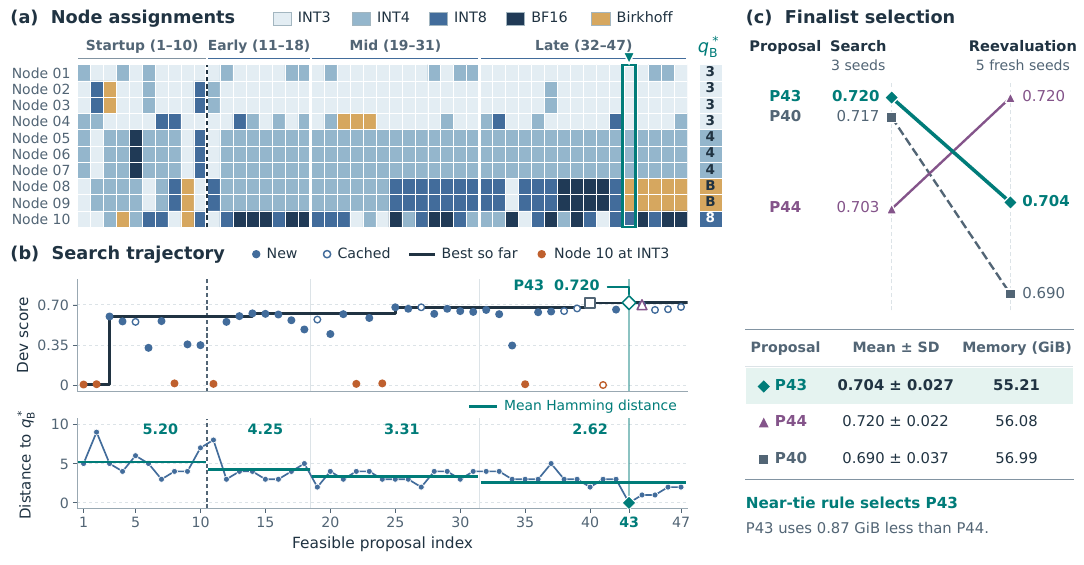}
\caption{\textbf{Search and selection with Birkhoff on \texttt{target10}.}
\textbf{(a)} Each column gives the versions at all 10 nodes.
The dashed line marks the end of startup. The box marks Proposal~43, the selected configuration \(\q_{\mathrm{B}}^*\).
\textbf{(b)} The upper plot shows 35 newly computed scores and
12 cached scores alongside the running maximum. The lower plot
counts nodes whose assignments differ from \(\q_{\mathrm{B}}^*\).
Horizontal segments give the means for the intervals in~(a).
\textbf{(c)} Lines connect each finalist's search score to its
mean over 5 fresh execution seeds. The table gives the latter
mean, the sample SD across seeds, and estimated memory for 6 shared instances.}
\label{fig:trajectory}
\Description{The best score rises from 60.0 percent during startup to 72.0 percent at
Proposal 43. Mean distance to the selected configuration decreases
from 5.20 to 2.62 nodes. All 8 scores below 5.0 percent occur with
an INT3 writer. Proposal 44 has the highest re-evaluation mean. The
near-tie rule selects Proposal 43, which uses 0.87 GiB less memory.}
\end{figure*}

As Figure~\ref{fig:trajectory}(b) shows, the best startup score is \(60.0\%\) at Proposal~3. The running
maximum first rises above this value at Proposal~13 (\(60.3\%\))
and reaches \(68.0\%\) at Proposal~25. From Proposal~12 through
Proposal~47, every configuration uses INT4 at Node~5--Node~7. We divide the trajectory into 4 phases for comparison
(Proposals~1--10, 11--18, 19--31, and 32--47).
Mean development scores rise across these phases from
\(33.4\%\) to \(51.1\%\), \(52.8\%\), and \(56.5\%\). To characterize convergence within each phase of \(n\) proposals, we compute the mean Hamming distance to \(\q_{\mathrm{B}}^*\), \((1/n)\sum_{t} d_H(\q^{t}, \q_{\mathrm{B}}^*)\), where \(d_H(\q^{t}, \q_{\mathrm{B}}^*) = \sum_{j=1}^{10} H_j^{t}\) counts differing nodes (\(H_j^{t}=1\) if \(q_j^{t}\neq q_{\mathrm{B},j}^*\) and \(0\) otherwise). Across the 1$^{st}$, 2$^{nd}$, 3$^{rd}$, and 4$^{th}$ phases, this mean Hamming distance decreases from \(5.20\) to \(4.25\), \(3.31\), and \(2.62\), respectively, indicating steady convergence toward \(\q_{\mathrm{B}}^*\). Proposal~40 matches the four-precision selection \(\q^*\).
It scores \(71.7\%\) at an estimated \(56.99\)~GiB.
Proposal~41 changes only the writer from INT8 to INT3.
The GPU memory falls by \(0.04\)~GiB, but the score drops to
\(0.3\%\).

The top 3 search scores in this window belong to Proposal~43
(\(72.0\%\)), Proposal~40 (\(71.7\%\)), and Proposal~44 (\(70.3\%\)).
On 5 fresh execution seeds, Proposal~44 ranks first at \(72.0\%\),
followed by Proposal~43 at \(70.4\%\) and Proposal~40 at \(69.0\%\)
(Figure~\ref{fig:trajectory}(c)). Proposal~44 differs from Proposal~43 only
in using BF16 for the writer. Proposal~44's \(1.6\%\) advantage over Proposal~43 falls
within the predefined near-tie tolerance. \texttt{CAMP} selects
Proposal~43, which requires an estimated \(55.21\)~GiB, \(0.87\)~GiB less than Proposal~44. These two proposals perform very similarly. On the same development tasks with fresh seeds, \(\q_{\mathrm{B}}^*\)
(Proposal~43) leads \(\q^*\) (Proposal~40) by \(1.4\%\).

\paragraph{Search methods and memory budgets.}

The preceding trajectory illustrates a single search run. To
validate the key design choices behind \texttt{CAMP}'s search
procedure, we next answer 3 questions: (1) how much accuracy
varies across feasible configurations at a fixed budget,
establishing why search is necessary; (2) whether top candidates
are reliable across seeds, motivating finalist re-evaluation; and (3) how \texttt{CAMP} behaves across different memory budgets.

\begin{figure*}[t]
\centering
\includegraphics[width=\linewidth]{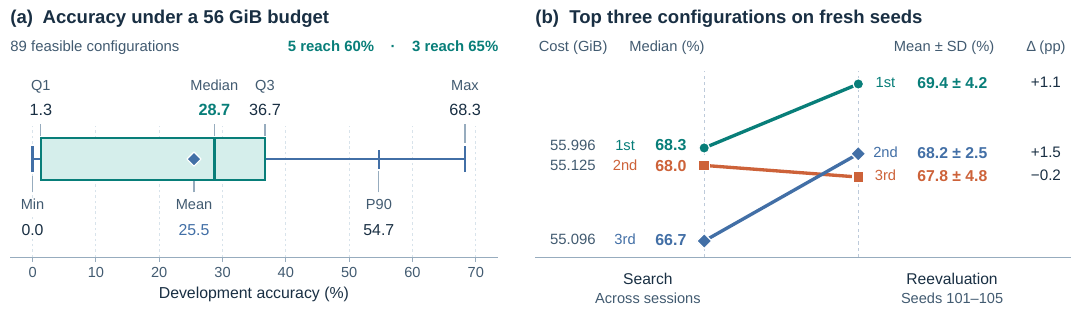}
\caption{\textbf{Exhaustive search at \(56\)~GiB.}
\textbf{(a)} The box spans the middle 50\% of development
accuracies across the 89 feasible configurations under per-node
accounting. Whiskers mark the extremes. The shaded band shows the
All-BF16 reference range (\(60.3\%\)--\(61.0\%\)).
\textbf{(b)} The top 3 configurations from the initial search
are re-evaluated on the same development tasks.}
\label{fig:ablation}
\Description{The 89 accuracies range from 0.0 to 68.3 percent with a
median of 28.7 percent. On fresh seeds the initial leader remains first
at 69.4 percent, while the second and third finalists swap order,
scoring 67.8 and 68.2 percent.}
\end{figure*}

\underline{Question 1}. We first check how much configuration choice matters when memory is fixed. In this diagnostic, we assign four compression schemes BF16, INT8, INT4, or INT3
independently to nodes and count memory per node.
Among \(4^{10}=1{,}048{,}576\) assignments, 89 satisfy the
\(56\)~GiB budget. Their accuracies on the same development tasks
range from \(0.0\%\) to
\(68.3\%\) with a median of \(28.7\%\), as Figure~\ref{fig:ablation}(a) shows. Only 5 configurations reach at
least \(60.0\%\), confirming that search among feasible configurations is important.

\underline{Question 2}. Even when all feasible configurations are scored, selecting the
winner from a single seed set is unreliable. Among the 89
configurations, the 3 highest initial scores are \(68.3\%\),
\(68.0\%\), and \(66.7\%\). On fresh execution seeds,
however, while the initial leader remains first at \(69.4\%\),
the second and third finalists swap order, scoring \(67.8\%\)
and \(68.2\%\), respectively (Figure~\ref{fig:ablation}(b)),
with all three lying within overlapping seed variance.
Because finalist ordering is not sufficiently reliable even
after exhaustive search, Algorithm~\ref{alg:MASC} reserves \(E_{\mathrm{val}}\)
evaluations to re-evaluate top candidates on fresh seeds.

\begin{figure}[t]
    \centering
    \includegraphics[width=0.60\linewidth]{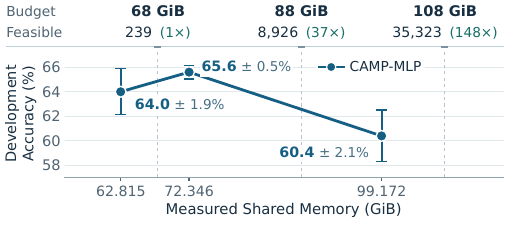}
    \caption{
        \textbf{Accuracy of \texttt{CAMP} across memory budgets on the development set.}
        Measured across the 68, 88, and 108~GiB budget tiers.
    }
    \label{fig:budget-sweep}
    \Description{
        CAMP development accuracy across three memory budgets:
        64.0 percent at 62.8 GiB measured memory (68 GiB budget),
        65.6 percent at 72.3 GiB (88 GiB budget),
        and 60.4 percent at 99.2 GiB (108 GiB budget).
    }
\end{figure}

\underline{Question 3}.
In the three-precision (BF16, INT8, INT4) shared-memory setting, we
examine how \texttt{CAMP} scales across three
memory budgets (68, 88, and 108~GiB; Figure~\ref{fig:budget-sweep}).
At the 68~GiB budget, \texttt{CAMP} achieves \(64.0 \pm 1.9\%\)
fresh-seed accuracy across execution seeds while using only
\(62.8\)~GiB of measured shared memory.
Relaxing the budget to 88~GiB further improves accuracy to
\(65.6 \pm 0.5\%\) with tighter cross-seed variance at \(72.3\)~GiB
measured memory.
At 108~GiB, \texttt{CAMP} achieves \(60.4 \pm 2.1\%\) fresh-seed accuracy
at \(99.2\)~GiB measured memory.

\subsection{Simplifying the Search Kernel with TPE}
\label{sec:catpe}

The Rank-MLP surrogate in Algorithm~\ref{alg:MASC} needs to train a neural network as the search history grows. To test whether \texttt{CAMP} remains feasible without training, we replace Rank-MLP with a training-free, tree-structured search kernel---TPE. Instead of fitting an MLP, TPE splits ranked trials in search history into preferred and remaining groups, estimates per-node densities \(\ell_i(q_i)\) and \(g_i(q_i)\) directly from history, and selects candidates maximizing \(\prod_{i=1}^{N}\ell_i(q_i)/g_i(q_i)\) while retaining the same offline memory gate, yielding CA-TPE. We evaluate CA-TPE on \texttt{target10} under the same four-precision space, \(58.0\)~GiB budget, and evaluation protocol as Section~\ref{sec:joint}, running \(3\) search seeds (up to \(47\) development evaluations each) followed by top-\(3\) re-evaluation on fresh execution seeds and deployment validation.

From one search seed, CA-TPE selects \(\q_{\mathrm{TPE}}^*=(3,3,3,4,8,8,8,8,8,8)\) and re-evaluates at \(69.6 \pm 3.0\%\) on the development set, whereas the other two seeds place INT3 on smaller downstream nodes and stall at \(29.8\%\)--\(38.0\%\). In deployment validation across \(3\) independent launches under the matched layout, \(\q_{\mathrm{TPE}}^*\) reproduces \(57.20\)~GiB static VRAM (\(57.21\)~GiB peak) in every launch, saving \(0.95\)~GiB below the All-INT4 reference (\(58.15\)~GiB). In a separate held-out evaluation over \(5\) fresh execution seeds, it achieves \(78.2\%\) on GSM8K and \(47.0\%\) on \texttt{arithchain}, outperforming All-BF16 (\(76.6\%\)/\(40.2\%\)), All-INT8 (\(76.6\%\)/\(41.8\%\)), and All-INT4 (\(68.2\%\)/\(32.6\%\)). Compared with \texttt{CAMP} using Rank-MLP (\(77.2\%\)/\(49.6\%\) at \(57.0\)~GiB), CA-TPE is \(1.0\%\) higher on GSM8K but trails by \(2.6\%\) on \texttt{arithchain}, remaining slightly behind \texttt{CAMP} using Rank-MLP overall. Table~\ref{tab:kernel_time} compares the per-step CPU overhead of the two search kernels under the \(58\)~GiB budget. Because TPE avoids iterative MLP retraining, it cuts total per-step latency by \(7.6\times\) at \(20\) trials (\(2.50\)~ms vs.\ \(19.03\)~ms) and \(6.5\times\) at \(47\) trials (\(2.94\)~ms vs.\ \(19.15\)~ms). Although total runtime in our vLLM setup is mainly spent executing the workflow itself, a training-free kernel simplifies deployment and avoids tuning training hyperparameters. Overall, TPE provides a lightweight kernel option within \texttt{CAMP}'s modular design, while Rank-MLP remains preferable for overall accuracy and cross-seed stability.

\begin{table}[t]
\centering\small
\caption{\textbf{Per-step CPU overhead of the search kernel on \texttt{target10} (\(58\)~GiB budget).}
Measured on a single CPU thread (excluding vLLM execution) over the \(10\)-node, \(4\)-precision space after \(20\) and \(47\) completed trials.
\textbf{Median} and \textbf{Mean} measure the time to propose the next configuration; \textbf{Total} also includes updating the search history.
Bold values indicate lower latency.}
\label{tab:kernel_time}
\tabsetup
\setlength{\tabcolsep}{3.5pt}
\begin{tabular}{lcccc}
\toprule
\rowcolor{TabHeaderBg}
\textbf{Kernel} & \textbf{Trials} & \textbf{Median (ms) \(\downarrow\)} & \textbf{Mean (ms) \(\downarrow\)} & \textbf{Total (ms) \(\downarrow\)} \\
\midrule
Rank-MLP & 20 & 19.02 & 17.37 & 19.03 \\
\rowcolor{OursRowBg}
TPE & 20 & \textbf{2.38} & \textbf{2.37} & \textbf{2.50} \\
\midrule
Rank-MLP & 47 & 19.14 & 17.52 & 19.15 \\
\rowcolor{OursRowBg}
TPE & 47 & \textbf{2.82} & \textbf{2.81} & \textbf{2.94} \\
\bottomrule
\end{tabular}
\end{table}

%% file: sections/5_conclusion.tex
\section{Conclusion}

This paper has formulated multi-agent system compression as a system-level constrained resource allocation problem. We have shown via the proof-of-concept experiments that isolated-model compression is insufficient because compression effects depend on cross-node interactions. We have proposed CAMP, which has combined offline memory screening, preference-ranking surrogate search, and fresh-seed reevaluation. On a ten-node workflow, CAMP has achieved 63.4\% held-out accuracy while reducing observed GPU memory from 108.9~GiB to 57.0~GiB, outperforming both the all-BF16 and all-INT4 baselines. We have also released the \texttt{arithchain} benchmark. Future work will extend the framework to computational budgets, dynamic runtime costs, input-adaptive compression, and so on.  